\documentclass[conference]{IEEEtran}
\usepackage[T1]{fontenc}
\usepackage{cite,amsmath,amssymb,booktabs,graphicx,microtype}
\usepackage{xcolor,tikz}
\usetikzlibrary{arrows.meta,shapes.gates.logic.US}
\usepackage{url,stfloats}
\usepackage{algorithm,algpseudocode}
\newcommand{\MainStage}[1]{%
  \Statex\colorbox{gray!14}{\parbox{\dimexpr\linewidth-2\fboxsep\relax}{%
  \strut{\color{black!55}\rule{2pt}{1.5ex}}\hspace{4pt}\textbf{\textit{#1}}\strut}}}
\newcommand{\SubStage}[1]{%
  \Statex\hspace*{\algorithmicindent}\colorbox{sea}{%
  \parbox{\dimexpr\linewidth-\algorithmicindent-2\fboxsep\relax}{%
  \strut{\color{teal}\rule{1.4pt}{1.2ex}}\hspace{4pt}\textbf{#1}\strut}}}
\definecolor{ink}{HTML}{1A324B}
\definecolor{teal}{HTML}{006D66}
\definecolor{rust}{HTML}{AE462D}
\definecolor{slate}{HTML}{486179}
\definecolor{line}{HTML}{AFBFCA}
\definecolor{sea}{HTML}{E8F5F1}
\definecolor{mist}{HTML}{F1F5F8}
\newcommand{\beads}{\textsc{Beads}}
\newcommand{\ckt}[1]{\texttt{#1}}
\newcommand{\er}{\mathrm{ER}}
\newcommand{\exc}{p_{\mathrm{exc}}}
\newcommand{\obs}{p_{\mathrm{obs}}}
\newcommand{\gain}[1]{\ensuremath{#1\times}}
\newcommand{\acc}{G_{\mathrm{ref}}}
\newcommand{\initialER}{\gain{11.48}}
\newcommand{\initialNMHD}{\gain{5.63}}
\newcommand{\initialNMED}{\gain{3.78}}

\begin{document}

\title{Accelerating Batch Error Estimation for\\Greedy Approximate Logic Synthesis via\\Deductive Fault Simulation}
\author{%
\IEEEauthorblockN{Bin~Sun\IEEEauthorrefmark{1}\IEEEauthorrefmark{2},\quad
Jiaping~Tang\IEEEauthorrefmark{1}\IEEEauthorrefmark{2}\IEEEauthorrefmark{3},\quad
Jing~Ye\IEEEauthorrefmark{1}\IEEEauthorrefmark{2}\IEEEauthorrefmark{3},\quad
and Huawei~Li\IEEEauthorrefmark{1}\IEEEauthorrefmark{2}\IEEEauthorrefmark{3}}
\IEEEauthorblockA{\IEEEauthorrefmark{1}State Key Laboratory of Processors, Institute of Computing Technology, Chinese Academy of Sciences, Beijing, China\\
\IEEEauthorrefmark{2}University of Chinese Academy of Sciences, Beijing, China\qquad
\IEEEauthorrefmark{3}CASTEST Co., Ltd., Beijing, China\\
sunbin23@mails.ucas.ac.cn\qquad
tangjiaping22s@ict.ac.cn\qquad
yejing@ict.ac.cn\qquad
lihuawei@ict.ac.cn}}
\maketitle

\begin{abstract}
Estimating the errors of local approximate changes (LACs) can dominate the runtime of greedy approximate logic synthesis. A change propagation matrix (CPM) shares output responses across LACs but may compute and store responses that no candidate needs. We observe that many infeasible LACs exceed the error budget on a small fraction of the sample. Among LACs that require the full sample, many rarely flip their targets or have most flips masked by logic. On any input where a LAC leaves the outputs unchanged, it inherits the current circuit's loss. Our batch error estimator, BEADS, processes inputs with high current loss first to expose budget violations early and uses LAC-oriented deductive fault simulation to propagate only changes that survive logic masking. BEADS accounts for repairs before rejecting a LAC and scores every feasible LAC exactly on the sample. On six EPFL circuits, BEADS achieves geometric mean speedups of \initialER{} for error rate (ER), \initialNMHD{} for normalized mean Hamming distance (NMHD), and \initialNMED{} for normalized mean error distance (NMED) over the fastest of four exact baselines for each initial query. With dual-phase target selection fixed, BEADS evaluates each batch from scratch yet selects the same edits and achieves a \gain{2.16} geometric mean end-to-end speedup over incremental CPM, which reuses cuts across rounds.
\end{abstract}


\begin{figure*}[!t]
\centering
\includegraphics[width=\textwidth]{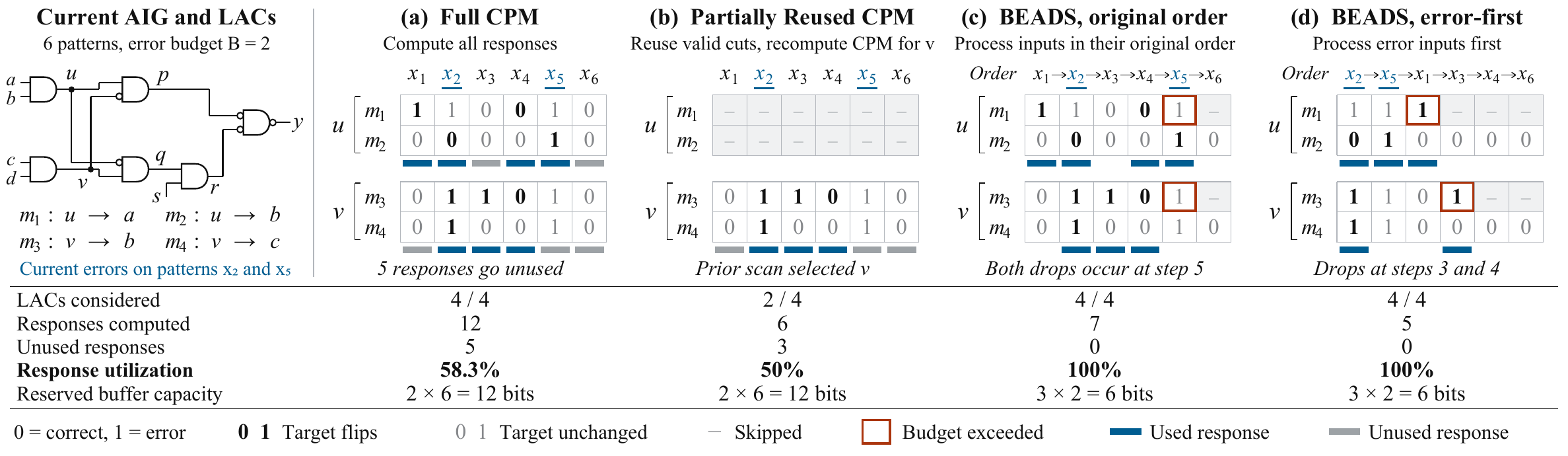}
\caption{One batch with an error budget of two across six patterns. A cell gives the candidate's error on one input. Each bar represents one target--pattern response available to both LACs at that target. Gray bars mark responses that no LAC requests. Panel (b) reuses valid cuts and recomputes responses for the previously selected target $v$. In (c) and (d), a red frame marks the first budget violation. This example checks one input at a time before FFR folding. For illustration, both CPMs reserve the full response array and the two sweeps reuse three two-bit fault sets for the sources $u$ and $v$. Table~\ref{tab:mem} reports measured storage.}
\label{fig:problem}
\end{figure*}
\section{Introduction}
Greedy approximate logic synthesis (ALS) trades a bounded loss of accuracy for reductions in circuit cost~\cite{scarabottolo2020als,jiang2017review}. Each round proposes local approximate changes (LACs), estimates their errors, and commits a feasible edit. The cost of batch error estimation grows along two dimensions. On the EPFL divider, 457,976 LACs and 10,240 input patterns define a matrix of nearly 4.7 billion losses. Each row corresponds to a candidate circuit and each column to a pattern.

How much of this matrix must an exact estimator evaluate? A feasible candidate needs its complete row sum. For an infeasible candidate, any partial sum above the budget suffices to reject it. The total work therefore depends on how many entries we visit in each row and how much each visit costs.

Prior work addresses these costs in different ways. \emph{Response reuse} lowers the cost per entry. A change propagation matrix (CPM)~\cite{su2018cpm} lets all LACs that flip the same node on a pattern share its output response. VECBEE~\cite{su2022vecbee} handles reconvergence with one-cuts, and SEALS~\cite{meng2022seals} shares the resulting loss change. Separating propagation from activation enables reuse but can waste work and space. In Fig.~\ref{fig:problem}(a), five of the 12 responses stored by the full CPM go unused. Dai \emph{et al.}~\cite{dai2025dual,dai2026dual} reduce CPM construction costs by restricting targets in incremental ALS rounds, reusing valid cuts from earlier rounds and updating affected ones. Even then, some responses go unused (Fig.~\ref{fig:problem}(b)), and periodic full scans still incur the cost of storing the full CPM. \emph{Candidate screening} shortens rows by testing nodes and LACs on small samples~\cite{meng2022seals}, estimating bounds for groups of replacements~\cite{meng2025resubals}, or tightening lower bounds before maximum-error verification~\cite{meng2026simals}. Even a perfect screen leaves every feasible candidate to score on the full sample.

\emph{Can we exploit the actual effects of LACs to jointly reduce the cost of evaluating each candidate--pattern pair and the number of pairs that must be evaluated, while preserving exact sampled error estimation?}

Our key observation is that many infeasible LACs can be rejected after only a fraction of the sample, while LACs that require the full sample often need little propagation per pattern. At a 1\% error-rate (ER) budget, the first 20\% of patterns suffice to reject 76.5--98.6\% of infeasible LACs across the five circuits in Fig.~\ref{fig:motivation}(b). For the LACs that remain feasible, most patterns either leave the target unchanged or mask its effect before it reaches an output. On the divider, 121,324 of the 363,504 feasible LACs flip their targets on an average pattern, yet only 121 change an output. This sparsity also helps identify which patterns to visit first. Whenever a LAC leaves the outputs unchanged, it inherits the current circuit's loss on that pattern. Large losses can thus expose violations early, though some LACs repair existing errors.~\textbf{An effective adaptive estimator should exploit the sparsity of LAC effects in two ways. It should prioritize patterns whose errors many candidates are likely to inherit so that infeasible candidates can exit early. For each remaining pair, it should propagate only changes that survive logic masking.}

Two challenges arise in applying this principle to a batch. First, the most informative patterns can differ across LACs. Predicting which ones matter for each candidate could itself require a table as large as the loss matrix. How can we expose budget violations early enough to skip the remaining pairs in each affected row without building such a table? Second, even for a LAC that requires the full sample, the gates it affects vary from pattern to pattern. How can we exploit sparse activation and logic masking to reduce the cost of each remaining pair while preserving opportunities to share work across LACs?

To this end, we propose BEADS, an adaptive batch error estimator. For the first challenge, we use \emph{error-first pattern ranking}. A single value per pattern, the current circuit's loss, lets us prioritize likely sources of error across the batch. After each block, we account for any errors a LAC repairs and discard it only if its cumulative loss exceeds the budget. For the second challenge, we develop \emph{LAC-oriented deductive fault simulation} by extending the classical algorithm~\cite{armstrong1972deductive} with two operations. Each live LAC acts as an inversion fault only when it flips its target. Before propagation, \emph{FFR-root folding} represents all LACs that flip the same fanout-free region (FFR) root on a given pattern by one root fault. Each gate forwards only faults that change its output. After propagation, \emph{root-level metric factorization} computes the loss change once per root and pattern and applies it only to the LACs that caused the flip.

Our contributions are as follows.
\begin{enumerate}
\item We show how sparse LAC effects link the cost of propagation to the order of evaluation. A masked effect stops locally and preserves a known loss that can guide pattern ranking.
\item We combine error-first pattern ranking with LAC-oriented deductive fault simulation in BEADS. BEADS shares propagation and loss computation across targets while returning an exact sampled score for each feasible LAC.
\item On six EPFL circuits, BEADS achieves geometric mean speedups of \initialER{} for ER, \initialNMHD{} for normalized mean Hamming distance (NMHD) and \initialNMED{} for normalized mean error distance (NMED) over the fastest of four exact baselines per initial query. Across 40 synthesis states, BEADS outperforms the faster of two exact CPM estimators by \gain{6.35} on average. Under dual-phase target selection, the geometric mean end-to-end speedup is \gain{2.16}.
\end{enumerate}

\section{Background and Related Work}
\subsection{The Batch Query in Structural ALS}
Structural ALS can replace a node by a constant~\cite{wu2016exapprox}, substitute another signal~\cite{venkataramani2013sasimi}, simplify logic~\cite{wu2020alfans}, or construct a new function by approximate resubstitution~\cite{meng2020alsrac,meng2025resubals}. Other work changes the surrounding search, for example by selecting multiple LACs~\cite{wang2024accals2} or exploring equivalent starting networks~\cite{sun2026eals}. Rivera-Solano \emph{et al.}~\cite{rivera2026ml} predict errors for gate elimination from circuit features. We focus on scoring a given batch of single-node alternatives exactly on a fixed sample.

Let $\acc$ denote the accurate reference, $G$ the current combinational circuit, and $X=(x_1,\ldots,x_M)$ a fixed sample. On input $x_i$, let $z_i$ and $y_i$ be the $O$-bit outputs of $\acc$ and $G$. Write $y_i^m$ for the output after applying only candidate $m$ to $G$. For loss $\ell$ and scale $D$, define
\begin{equation}
 L_m=\sum_{i=1}^M \ell(y_i^m,z_i),\qquad E_m=\frac{L_m}{M D}.
 \label{eq:loss}
\end{equation}
For error rate (ER), $\ell$ is the indicator of unequal output vectors and $D=1$. For normalized mean Hamming distance (NMHD), $\ell$ counts differing bits and $D=O$. For normalized mean error distance (NMED), $\ell$ is the absolute difference of the two unsigned integers and $D=2^O-1$.

Given an integer loss budget $B$, the query returns every $m$ with $L_m\le B$ and its exact $L_m$. A normalized bound $\epsilon$ corresponds to $B=\lfloor\epsilon M D\rfloor$. An infeasible candidate needs only a certificate that $L_m>B$. Exactness here refers to the specified patterns and budget. A separate validation step is needed to infer error on unseen inputs or guarantee a worst-case bound~\cite{meng2023mecals}.

\subsection{Node Responses and Candidate Scores}
For an input $x_i$, let $P_{u,i}$ denote the output difference vector caused by complementing node $u$, and let $d_{m,i}$ indicate whether LAC $m$ changes $u$. For a LAC targeting $u$, $y_i^m=y_i\oplus P_{u,i}$ if $d_{m,i}=1$ and $y_i^m=y_i$ otherwise. The corresponding node sensitivity~\cite{meng2022seals} is
\begin{equation}
 s_{u,i}=\ell(y_i\oplus P_{u,i},z_i)-\ell(y_i,z_i).
 \label{eq:sens}
\end{equation}
The LAC adds $\sum_i d_{m,i}s_{u,i}$ to the current loss. A CPM can compute $P_{u,i}$ even when $d_{m,i}=0$ for all live LACs at $u$. VECBEE~\cite{su2022vecbee} can limit simulation depth at a cost in accuracy. SEALS~\cite{meng2022seals} precomputes $s_{u,i}$ on the larger sample before scoring survivors.

Dai \emph{et al.}~\cite{dai2025dual,dai2026dual} alternate a comprehensive scan with restricted rounds. They retain valid disjoint cuts, update affected cuts and compute the current responses needed for selected targets and their dependencies. Even if a cut remains valid, a changed side input can alter a Boolean difference. Cut reuse reduces construction work. Storing current responses incurs a separate cost. With $w$ patterns resident at once, an explicit CPM needs $w$ bits per stored node--output pair, even if no candidate uses that response. Restricting targets can reduce this set during incremental rounds, but periodic full scans still require broad coverage. A blocked implementation can bound $w$ independently of the sample size. BEADS can evaluate either candidate pool.

\subsection{Simulation Strategies}
Pattern-parallel single-fault propagation (PPSFP)~\cite{waicukauski1985ppsfp} packs inputs for one fault. Fault-parallel simulation packs faults for one input. As faults drop out, Gu \emph{et al.}~\cite{gu2024ddpfsim} switch DDP-Fsim from FFR parallelism to pattern parallelism. In RIROS, Tang \emph{et al.}~\cite{tang2025riros} jointly schedule faults and circuit regions at the register-transfer level to balance work across cores.

Deductive simulation~\cite{armstrong1972deductive} derives the set of faults changing each signal from the fault-free signal values and the fault lists at its fanins. Concurrent simulation~\cite{ulrich1974concurrent,huang2006simulation} maintains local faulty gate instances. An instance with changed inputs may persist even when its output matches the good value. BEADS uses a single thread and packs multiple inputs into each entry of a deductive fault list.
\begin{figure*}[!t]
\centering
\includegraphics[width=.97\textwidth]{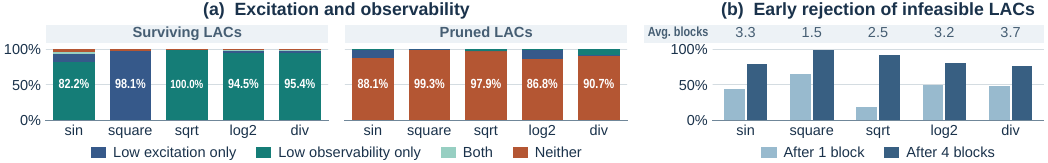}
\caption{Candidate behavior at 1\% ER. (a) Bars group surviving and pruned LACs by which of the two rates are at most 5\%. Labels give the largest share in each bar, rounded to one decimal place. (b) Bars show the cumulative share of infeasible LACs rejected after 512 and 2,048 inputs. The top row gives the mean number of blocks processed per rejected LAC out of 20.}
\label{fig:motivation}
\end{figure*}

\section{Motivation}
\label{sec:mot}
\subsection{What Can a Batch Share?}
Let $e_i=\ell(y_i,z_i)$ denote the current loss and $\mathbf e=(e_1,\ldots,e_M)^{\mathsf T}$. Using the sensitivity in~\eqref{eq:sens}, the candidate--pattern loss matrix satisfies
\begin{equation}
 \mathbf L=\mathbf 1\mathbf e^{\mathsf T}+\boldsymbol{\Delta},\qquad
 \Delta_{mi}=d_{m,i}s_{u_m,i}.
 \label{eq:matrix}
\end{equation}
Each row sums to $L_m$ in~\eqref{eq:loss}. The shared term has rank at most one. A correction vanishes whenever the LAC is inactive or masked, and may be negative when an edit repairs an error. The identity holds for all three metrics. How often corrections vanish is an empirical question. BEADS materializes neither matrix.

\subsection{Feasible Changes Can Still Be Cheap to Propagate}
To isolate the effect of masking, we first consider a circuit whose outputs match the reference. For each LAC, the activation rate $\exc$ is the fraction of inputs on which it flips its target. Conditional observability $\obs$ is the fraction of those flips that change at least one primary output (PO). We set $\obs=0$ if the LAC never activates. For the per-input means in Section~I, we count feasible edits that flip their target or change any PO on each input and average each count over all 10,240 inputs. Section~\ref{sec:exp} describes candidate generation.

For a single replacement, any change at the outputs requires a change at the target. When $y_i=z_i$ for all $i$, the empirical error rate therefore satisfies
\begin{equation}
 \er_m=\exc\obs,\quad
 \er_m\le\epsilon\ \Longrightarrow\
 \min(\exc,\obs)\le\sqrt{\epsilon}.
 \label{eq:mot}
\end{equation}
This identity uses conditional observability and requires no independence assumption. An ER budget of 1\% implies a 10\% bound on at least one factor. We use a stricter 5\% cutoff to identify LACs with especially sparse activation or low observability. This cutoff plays no role in the algorithm.

Across the five circuits in Fig.~\ref{fig:motivation}(a), 95.9--100\% of feasible candidates meet this stricter condition. Among infeasible LACs, 86.8--99.3\% have neither property. On \ckt{square}, 52 of 53 feasible edits have low activation alone. On \ckt{div}, 95.4\% have low observability alone, and another 2.8\% have both properties. Even a candidate with frequent local changes can generate little output activity.

\emph{Implication.} The simulator can skip an empty source word and stop carrying a difference as soon as a gate masks its last active bit. Even a sparse 512-bit mask can contain a set bit. The actual savings depend on how changes align across patterns and on which candidates share a word.

\subsection{Infeasible Changes Have Different Lifetimes}
At a 1\% ER budget, 10,240 inputs allow 102 errors. The 103rd error determines infeasibility, wherever it occurs. Fig.~\ref{fig:motivation}(b) shows that the first 512 inputs identify 19.0--65.5\% of infeasible candidates. The first four blocks identify 76.5--98.6\%. On \ckt{sqrt}, for example, the rejection fraction rises from 19.0\% to 92.3\% in these three additional blocks.

\emph{Implication.} A single screen can leave many infeasible LACs in the batch. After each check, a shared root can skip inputs requested only by rejected LACs.

These observations have distinct scopes. Equation~\eqref{eq:mot} describes ER with matching baseline outputs. For NMED, even frequent observable flips can contribute little loss if they affect only low-order bits. Once $G$ differs from $\acc$, an output change can repair an error. The algorithm below relies only on exact Boolean propagation and nonnegative per-pattern losses, so neither circumstance invalidates pruning.
\subsection{Which Inputs Should Come First?}
Once ALS has introduced errors, the sparsity that limits propagation also gives a way to shorten candidate lifetimes. In Fig.~\ref{fig:problem}(c)--(d), both $m_1$ and $m_3$ inherit the errors on $x_2$ and $x_5$. Visiting these patterns first moves their budget violations from step five to steps three and four, respectively. This reduces the number of evaluated pairs from 22 to 19. Neither candidate is still live when $x_4$ arrives, reducing propagation requests from seven to five.
For any prefix $S$ of $k$ inputs, a candidate's partial loss is
\begin{equation}
 \label{eq:prefix}L_m(S)=\sum_{i\in S}e_i+\sum_{i\in S}\Delta_{mi}.
\end{equation}
Taking the $k$ largest current losses maximizes the first sum simultaneously for all rows. If corrections vanish on those inputs, the first sum is the actual partial loss. Corrections can change the ranking, so the same order need not minimize runtime. If $G$ is feasible, the first sum alone can never exceed $B$. Its value lies in reducing the additional loss needed to cross $B$ early. With matching outputs every $e_i$ is zero, so the order stays unchanged.

An earlier violation saves a block only if it crosses a block boundary. Moreover, dropping a LAC removes a shared response only when it eliminates the last request for that response. We therefore measure both candidate lifetimes and actual propagation requests in Section~\ref{sec:new}.

\begin{figure*}[!t]
\centering
\resizebox{\textwidth}{!}{
\begin{tikzpicture}[x=1mm,y=-1mm,
  every node/.style={font=\rmfamily\mdseries\fontsize{8.9}{9.35}\selectfont,
    inner sep=0pt,outer sep=0pt,text=black},
  title/.style={font=\rmfamily\bfseries\fontsize{9.7}{10.25}\selectfont},
  sub/.style={font=\rmfamily\mdseries\fontsize{8.4}{8.8}\selectfont},
  stage/.style={font=\rmfamily\mdseries\fontsize{8.9}{9.35}\selectfont,
    text height=1.85ex,text depth=.42ex},
  frame/.style={draw=black,fill=white,line width=.55pt},
  wire/.style={draw=black,line width=.6pt,line join=round},
  flow/.style={wire,-{Latex[length=1.8mm,width=1.55mm]}}]
\path[use as bounding box] (0,0) rectangle (192,35.85);
\draw[black,dash pattern=on 2pt off 1.55pt,line width=.4pt]
  (55.5,13.4)--(.25,18.1) (191.7,13.4)--(191.75,18.1);
\draw[frame] (.3,.3) rectangle (24,13.4);
\node[title] at (12.15,6.85) {Greedy ALS};
\draw[flow] (24,5.25)--(55.5,5.25);
\node[sub] at (39.75,2.65) {LACs + error limit};
\draw[flow] (55.5,8.35)--(24,8.35);
\node[sub] at (39.75,10.95) {Feasible LACs + errors};
\draw[frame,line width=.7pt] (55.5,.3) rectangle (191.7,13.4);
\node[title] at (123.6,2.98) {BEADS\qquad\textmd{Error-first pattern ranking}\enspace$\longrightarrow$\enspace\textmd{LAC-oriented deductive fault simulation}};
\draw[frame] (56.7,5.5) rectangle (190.5,12.25);
\node at (90.45,8.875) {\textbf{Outer loop}\quad 512 patterns per block};
\draw[frame,line width=.45pt] (124.2,6.47) rectangle (189.3,11.28);
\node at (156.75,8.875) {\textbf{Inner loop}\quad Live LACs by root};
\draw[frame] (.25,18.1) rectangle (39.75,28.9);
\draw[frame] (61,18.1) rectangle (112,28.9);
\draw[frame] (133.25,18.1) rectangle (191.75,28.9);
\node[stage] at (20,21.2) {(a) FFR-Root Folding};
\node[stage] at (86.5,21.2) {(b) Deductive Sweep};
\node[stage] at (162.5,21.2) {(c) Root-Level Metric Factorization};
\node[sub] at (20,25.95) {Merge flips at each root};
\node[sub] at (86.5,25.95) {Propagate nonzero masks};
\node[sub] at (162.5,25.95) {Accumulate each LAC's loss};
\draw[flow] (39.75,23.5)--(61,23.5);
\draw[flow] (112,23.5)--(133.25,23.5);
\node[sub] at (50.38,21.15) {Root flips};
\node[sub] at (122.63,21.15) {Output flips};
\draw[flow] (162.5,28.9)--(162.5,33.6)--(20,33.6)--(20,28.9);
\node[fill=white,inner xsep=1.7mm] at (91,33.6) {Next block for LACs with $L_m\le B$};
\draw[flow] (162.5,33.6)--(168.4,33.6);
\fill (162.5,33.6) circle (.48mm);
\node at (180.6,33.6) {Drop if $L_m>B$};
\end{tikzpicture}%
\unskip}
\caption{BEADS ranks patterns once per batch. For each ranked block, the LAC-oriented simulator folds requests, propagates faults and scores candidates. Each budget check determines who can request propagation on the next block. The loops shown apply within one chunk of roots.}
\label{fig:overview}
\end{figure*}

\section{The BEADS Framework}
\label{sec:method}
BEADS reduces the number of evaluated pairs by ranking patterns to expose budget violations early. It reduces the cost per pair by sharing propagation among live LACs. The two decisions interact through the set of candidates that reach each block (Fig.~\ref{fig:overview} and Algorithm~\ref{alg:beads}).

Let $\mathcal A_t$ contain the LACs still under evaluation at the start of block $J_t$. This block contributes $|\mathcal A_t|\,|J_t|$ candidate--pattern pairs. For $i\in J_t$, define the request for a flip at target $u$ by
\begin{equation}
 R_{u,i}=\bigvee_{m\in\mathcal A_t:\,u_m=u}d_{m,i}.
 \label{eq:request}
\end{equation}
If $R_{u,i}=0$, no live LAC needs that response. Ranking can shrink $\mathcal A_t$ before a costly pattern arrives. Within that set, the simulator skips inactive targets and stops each effect on paths where it is masked. Thus a candidate may require its entire row sum while requesting very little propagation.

\subsection{Error-First Pattern Ranking}
\label{sec:ordering}
The first challenge is to expose violations early without predicting the loss of every pair. In~\eqref{eq:prefix}, the first sum is shared by all candidates, whereas the second depends on the LAC. We use the shared term to choose the order and both terms to decide when to stop.
The current simulation supplies one ranking key $e_i$ per pattern. A shared order keeps all live LACs on the same inputs, allowing the simulator to merge their requests. We generate the LACs in the original order, then stably sort input indices by decreasing $e_i$. For ER this places erroneous inputs first. For NMHD and NMED the keys are the Hamming count and unsigned absolute distance, respectively. We permute inputs and reference outputs together, pack consecutive groups of 512 and recompute current gate values for the packed inputs. If current and reference outputs match, we use the original blocks directly.

For $M$ patterns, sorting costs $O(M\log M)$ comparisons and $O(M)$ index space. Repacking and simulating the circuit again are also charged to the query. This work is shared across the batch.

Reordering preserves every complete row sum. The shared term alone can overestimate the loss of a particular LAC. In Fig.~\ref{fig:problem}(d), the first two patterns contribute two errors to the current circuit but only one to $m_2$, which repairs the error on $x_2$. BEADS applies all corrections in the block before testing the cumulative loss against $B$. Once that loss exceeds $B$, no remaining pattern can reverse the violation because each pattern contributes a nonnegative loss.

\subsection{LAC-Oriented Deductive Fault Simulation}
\label{sec:lacdfs}
The second challenge is to share propagation without losing the identity of each LAC. Classical deductive fault simulation~\cite{armstrong1972deductive} tells us which faults change each output. In ALS, a LAC acts as an inversion fault only when it flips its target, and the evaluator must recover a separate loss for every LAC. BEADS extends the deductive sweep with two operations, one at its input and one at its output (Fig.~\ref{fig:overview}).

Consider $m_a$ and $m_b$ at the inputs of $r=a\land b$ in Fig.~\ref{fig:fold}. If either LAC flips $r$ on a given pattern, the downstream circuit sees the same change. FFR-root folding records which patterns make each LAC flip $r$ and sends their union to the sweep as one root fault. Root-level metric factorization then uses those records to recover two individual losses from the shared output response.

\subsubsection{FFR-Root Folding}
\label{sec:fold}
All paths from a target $u$ in a fanout-free region (FFR) to the primary outputs cross its root $r$. On a fixed input, every LAC that changes $r$ presents the same complemented value to the downstream circuit. The challenge is to identify these inputs separately for each LAC. A target flip alone is insufficient.

After ranking, BEADS uses the packed values of $G$. For a block $J$, let $g_u$ and $f_m$ be the values of target $u$ and its proposed replacement, packed one bit per input. Their difference $\Delta_m=g_u\oplus f_m$ marks the inputs on which $m$ activates.

Fig.~\ref{fig:fold} shows the first four inputs. We write $a,b$ for $m_a,m_b$ in subscripts. Replacing $a$ changes \texttt{1110} to \texttt{0100}, giving $\Delta_a=\texttt{1010}$. Replacing $b$ changes \texttt{1101} to \texttt{1010}, giving $\Delta_b=\texttt{0111}$. On input~3 both LACs activate when tried separately. Since $b=0$, flipping $a$ leaves $r$ unchanged. Since $a=1$, flipping $b$ changes $r$. Merging $\Delta_a$ and $\Delta_b$ would lose this distinction.

\begin{figure}[!htb]
\centering
\begin{tikzpicture}[x=1mm,y=-1mm,
  every node/.style={font=\rmfamily\fontsize{8.25}{8.9}\selectfont,
    inner sep=0pt,outer sep=0pt,text=black},
  num/.style={font=\ttfamily\bfseries\fontsize{8.35}{8.9}\selectfont},
  wire/.style={line width=.52pt,line join=round},
  live/.style={draw=active,line width=.86pt,line join=round},
  edgeflip/.style={live,-{Latex[length=1.4mm,width=1.25mm]}},
  poedge/.style={wire,-{Latex[length=1.4mm,width=1.25mm]}},
  gate/.style={draw=black,line width=.52pt,logic gate inputs=nn,minimum height=4.6mm,fill=white}]
\definecolor{active}{RGB}{0,0,165}
\path[use as bounding box] (0,0) rectangle (87,44.9);
\draw[dashed,line width=.4pt] (.55,3.05) rectangle (28.1,20.3);
\node[fill=white,inner xsep=1mm] at (14.35,3.05) {Fanout-free region};
\node[and gate US,gate] (root) at (20.1,11.95) {};
\foreach \h/\k/\v/\i in {8.6/a/1110/1,15.3/b/1101/2}{
  \node[anchor=east] at (12.75,\h) {$\k{=}$\texttt{\v}};
  \draw[wire] (13.85,\h)--(15.65,\h)|-(root.input \i);
  \fill (13.85,\h) circle (.45mm);}
\draw[wire] (root.output)--(25.35,11.95);
\fill[active] (25.35,11.95) circle (.62mm);
\node[text=active] at (25.35,9.55) {$r$};
\draw[live] (25.35,11.95)--(40,11.95);
\node[text=active,num] at (33.9,9.55) {1110};
\fill[active] (40,11.95) circle (.55mm);
\node[and gate US,gate] (up) at (49.4,7.1) {};
\node[and gate US,gate] (lo) at (49.4,16.8) {};
\node[xor gate US,gate] (xo) at (66,11.95) {};
\draw[edgeflip] (40,11.95)|-(up.input 2);
\draw[edgeflip] (40,11.95)|-(lo.input 1);
\draw[wire] (up.input 1)--++(-2.35,0)|-(43.65,1.85);
\draw[poedge] (43.65,1.85)--(72.6,1.85);
\fill (43.65,1.85) circle (.45mm);
\node[anchor=east] at (42.3,1.85) {$c{=}$\texttt{1011}};
\draw[wire] (lo.input 2)--++(-2.35,0)--++(0,1.5);
\node at (43.35,21.25) {$d{=}$\texttt{0001}};
\draw[edgeflip] (up.output)--(60.05,7.1)|-(xo.input 1);
\draw[wire] (lo.output)--(60.05,16.8)|-(xo.input 2);
\node[num,text=active] at (57.15,4.42) {1010};
\node[num,text=black!70] at (57.15,19.5) {0000};
\draw[edgeflip] (xo.output)--(72.6,11.95);
\draw[edgeflip] (34,11.95)--(34,23.9)--(72.6,23.9);
\fill[active] (34,11.95) circle (.48mm);
\foreach \y/\k/\v/\clr in {1.85/2/0000/black!70,11.95/1/1010/active,23.9/0/1110/active}{
  \node at (75.2,\y) {$y_{\k}$};
  \node[num,text=\clr] at (82.1,\y) {\v};}
\draw[line width=.37pt] (.5,26.5)--(86.55,26.5);
\foreach \x/\lab in {8.85/LAC,26/Flip $\Delta_m$,42.5/$O_{u{,}r}$,59/Mask $A_m$,77.5/Union $U_r$}{
  \node at (\x,29.35) {\lab};}
\draw[line width=.33pt] (.6,31.85)--(86.55,31.85);
\foreach \h/\id/\val/\dm/\om/\am in {35.4/a/0100/1010/1101/1000,41.45/b/1010/0111/1110/0110}{
  \node at (8.85,\h) {$\id\gets\texttt{\val}$};
  \node[num] at (26,\h) {\dm};
  \node at (34.25,\h) {$\land$};
  \node[num] at (42.5,\h) {\om};
  \node at (50.75,\h) {$=$};
  \node[num,text=active] at (59,\h) {\am};}
\draw[live] (64.7,35.4)--(67.25,35.4)--(67.25,41.45)--(64.7,41.45);
\draw[edgeflip] (67.25,38.425)--(71.7,38.425);
\node[num,text=active] at (77.5,38.425) {1110};
\end{tikzpicture}%

\caption{Two alternatives in one FFR. The bottom rows identify the inputs on which each LAC flips $r$. The mask $U_r=\texttt{1110}$ marks requested flips of $r$, whose original value is $\texttt{1100}$. The labels at $y_2,y_1,y_0$ are output flip masks.}
\label{fig:fold}
\end{figure}

Let $O_{u,r}$ mark the inputs on which flipping $u$ flips $r$. Each LAC retains its own root flip mask
\begin{equation}
 A_m=\Delta_m\land O_{u,r}.
 \label{eq:root}
\end{equation}
For the AND gate, $O_{a,r}=g_b$ and $O_{b,r}=g_a$. Thus $A_a=\texttt{1000}$ selects input~1, while $A_b=\texttt{0110}$ selects inputs 2 and~3.

\emph{One source for both LACs.}
BEADS keeps both masks for scoring. For propagation it takes the union over the live LACs $\mathcal L_r$,
\begin{equation}
 U_r=\bigvee_{m\in\mathcal L_r}A_m .
 \label{eq:union}
\end{equation}
Here $\texttt{1000}\lor\texttt{0110}=\texttt{1110}$. A single source $(r,\texttt{1110})$ represents both LACs downstream. If $U_r=0$, the engine omits this injection and charges each live LAC the current circuit's block loss.

\emph{Computing local observability.}
Each non-root node $u$ has a unique output-reaching successor $v$ toward the root. A reverse traversal assigns roots at fanout stems and primary outputs, including outputs that also drive logic. Within a block, BEADS sets $O_{r,r}=\mathbf 1$ and works backward,
\begin{equation}
 O_{u,r}=(g_v^{\lnot u}\oplus g_v)\land O_{v,r}.
 \label{eq:localobs}
\end{equation}
Here $g_v^{\lnot u}$ evaluates $v$ with every occurrence of $u$ complemented. The first factor tests whether the flip passes through $v$. The second tests the rest of the path. The result applies to every LAC at $u$.

\begin{algorithm}[!t]
\caption{BEADS batch error estimation}
\label{alg:beads}
\begingroup
\fontsize{8.2pt}{8.85pt}\selectfont
\algrenewcommand\algorithmicindent{0.75em}
\setlength{\fboxsep}{1pt}
\begin{algorithmic}[1]
\Statex \textbf{Input}\enspace\parbox[t]{.86\linewidth}{Circuit $G$, LACs $\mathcal M$, patterns $X$, reference outputs $z$, loss $\ell$, budget $B$}
\Statex \textbf{Output}\enspace Feasible LACs and their sampled loss sums
\MainStage{Error-first pattern ranking and batch preparation}
\State $g,y\gets\Call{Simulate}{G,X}$, \quad  $r(\cdot)\gets\Call{AssignFFRRoots}{G}$
\State $\mathcal L_r\gets\{m\in\mathcal M:r(u_m)=r\}$ for each root $r$
\State $L_m\gets 0$ for all $m$, \quad $e_i\gets\ell(y_i,z_i)$ for all $i$
\State $\rho\gets(\ell\text{ is ER})\land(y=z)$
\State $\pi\gets\Call{StableDescendingOrder}{e}$
\State $(J_1,\ldots,J_T)\gets\Call{PatternBlocks}{X,\pi,512}$
\State Align $g,y,z,e$ with the same block order
\State $L_G(J)\gets\sum_{i\in J}e_i$ for each block $J$
\MainStage{LAC-oriented deductive fault simulation}
\ForAll{nonempty ranges $I$ in $([1,1],[2,T])$ in order}
  \State $\mathcal C\gets\Call{Pack}{\{r:\mathcal L_r\ne\emptyset\},128}$
  \ForAll{chunks $C\in\mathcal C$}
    \ForAll{$t\in I$ in order}
      \State $R\gets\{r\in C:\mathcal L_r\ne\emptyset\}$, \quad $J\gets J_t$
      \State \textbf{if} $R=\emptyset$ \textbf{then break}
      \State $U\gets\mathbf{0}$ on $C$
      \SubStage{(a) FFR-Root Folding}
      \ForAll{$r\in R$}
        \State Compute $O_{u,r}$ within the FFR by~\eqref{eq:localobs}
        \State $A_m\gets(g_{u_m}[J]\oplus f_m[J])\land O_{u_m,r}$ for $m\in\mathcal L_r$
        \State $U_r\gets\bigvee_{m\in\mathcal L_r} A_m$
      \EndFor
      \SubStage{(b) Pattern-Parallel Deductive Sweep}
      \State $\Phi\gets\Call{DeductiveSweep}{G,g[J],C,U,\rho}$ \hfill (Alg.~\ref{alg:sweep})
      \SubStage{(c) Root-Level Metric Factorization and Rejection}
      \ForAll{$r\in R$}
        \State $\delta_r\gets\Call{LossChange}{\Phi_r,y[J],z[J],\ell,\rho}$
        \ForAll{$m\in\mathcal L_r$}
          \State $L_m\gets L_m+L_G(J)+\sum_{i\in J} A_m[i]\,\delta_{r,i}$
        \EndFor
        \State $\mathcal L_r\gets\{m\in\mathcal L_r:L_m\le B\}$
      \EndFor
    \EndFor
  \EndFor
\EndFor
\State \Return $\{(m,L_m):m\in\bigcup_r\mathcal L_r\}$
\end{algorithmic}
\endgroup
\end{algorithm}

\subsubsection{Pattern-Parallel Deductive Sweep}
\label{sec:stream}
Folding identifies the requested root inversions. A shared traversal must preserve their identities. When paths reconverge, two changes caused by one root must be evaluated together. Changes caused by different roots describe different circuits, even if they occur on the same input. BEADS preserves this distinction by deducing a sparse fault list at each gate.

\emph{What a fault list represents.}
In classical deductive simulation~\cite{armstrong1972deductive}, a signal's list identifies the single faults that change its value on a given input. Let $C$ be one chunk of roots. For input $i$ in block $J$, let $g_v^{(r,i)}$ be the value of $v$ when only root $r$ is subject to inversion. If $U_r[i]=0$, no inversion occurs and $g_v^{(r,i)}=g_v[i]$. The list for that input is
\[
 \mathcal L_v^{(i)}=\{r\in C:g_v^{(r,i)}\ne g_v[i]\}.
\]
Storing these sets separately would repeat root IDs across inputs. BEADS groups the inputs by root in one fault list per signal,
\[
 \mathcal D_v=\{(r,D_{v,r}):r\in C,\ D_{v,r}\ne\mathbf 0\},
\]
where $D_{v,r}[i]=g_v^{(r,i)}\oplus g_v[i]$. Each entry associates one chunk-local root ID with a 512-bit word. An absent ID denotes a zero word. Projecting onto bit $i$ recovers the classical list $\mathcal L_v^{(i)}=\{r:D_{v,r}[i]=1\}$. Each ID represents an independent single-fault scenario, and each bit represents an input. At the root itself, $D_{r,r}=U_r$ by~\eqref{eq:union}. Multiple LACs can request the same inversion on a given input. They contribute just one bit to this entry.

\emph{How a gate deduces its output list.}
Consider a two-input gate $v=h(p,q)$ before any local injection. For a root $r$ arriving at the gate, its exact effect is
\begin{equation}
 D_{v,r}=h(g_p\oplus D_{p,r},g_q\oplus D_{q,r})\oplus g_v .
 \label{eq:gate}
\end{equation}
Reevaluating $h$ for each root would repeat work. The two first-order Boolean differences depend only on the good inputs. The mixed difference depends only on the truth table.
\begin{equation}
\begin{aligned}
 \partial_p h &= h(0,g_q)\oplus h(1,g_q),\\
 \partial_q h &= h(g_p,0)\oplus h(g_p,1),\\
 \partial_{pq} h &= h(0,0)\oplus h(0,1)\oplus h(1,0)\oplus h(1,1).
\end{aligned}
\label{eq:deriv}
\end{equation}
For $x=D_{p,r}$ and $w=D_{q,r}$, expanding~\eqref{eq:gate} over the four possible input changes gives
\begin{equation}
\begin{aligned}
 D_{v,r}={}&(\partial_p h\land x)\oplus(\partial_q h\land w)\\
           &{}\oplus(\partial_{pq}h\land x\land w).
\end{aligned}
\label{eq:joint}
\end{equation}
All operations are bitwise. BEADS computes~\eqref{eq:deriv} once per gate per sweep. The mixed coefficient selects whether to include the last term. An ID present on only one side needs just the corresponding first-order term. For a shared ID, the mixed term accounts for simultaneous changes on reconverging paths. It vanishes for XOR and is essential for AND.

\begin{figure}[!t]
\centering
\begin{tikzpicture}[x=1mm,y=-1mm,
 every node/.style={font=\rmfamily\fontsize{8.15}{8.7}\selectfont,inner sep=0pt,outer sep=0pt},
 wire/.style={line width=.55pt,line join=round},
 tag/.style={font=\rmfamily\fontsize{7.8}{8.15}\selectfont,inner sep=.3mm,fill=white},
 gate/.style={draw=black,line width=.58pt,logic gate inputs=nn,minimum height=5.0mm,fill=white},
 outgoing/.style={wire,-{Latex[length=1.5mm,width=1.35mm]}}]
\definecolor{dfsblue}{RGB}{0,0,165}
\def\bw#1{\texttt{\textbf{#1}}}
\def\matchbit#1#2{\texttt{\textbf{#1\textcolor{dfsblue}{\underline{1}}#2}}}
\path[use as bounding box] (0,0) rectangle (87.5,44);
\node[and gate US,gate] (up) at (18.3,11.8) {};
\node[and gate US,gate] (lo) at (18.3,32.2) {};
\node[or gate US,gate] (p) at (38.6,7.6) {};
\node[or gate US,gate] (q) at (38.6,36.4) {};
\node[and gate US,gate,minimum height=6mm] (v) at (67.5,22) {};
\draw[wire] (1,22)--(12.65,22);
\fill (1,22) circle (.48mm);
\fill (12.65,22) circle (.53mm);
\node[tag,anchor=west] at (0,19.4) {$r_2$: \matchbit{10}{1}};
\draw[wire] (12.65,22)|-(up.input 2);
\draw[wire] (12.65,22)|-(lo.input 1);
\draw[wire] (up.input 1)--(up.input 1 -| 1,0);
\draw[wire] (lo.input 2)--(lo.input 2 -| 1,0);
\node[tag,anchor=west] at (.1,8.0) {$c{=}$\texttt{1010}};
\node[tag,anchor=west] at (.1,36.0) {$d{=}$\texttt{0011}};
\draw[wire] (1,4.2)--(32.5,4.2)|-(p.input 1);
\draw[wire] (1,39.8)--(32.5,39.8)|-(q.input 2);
\fill (1,4.2) circle (.48mm);
\fill (1,39.8) circle (.48mm);
\node[tag,anchor=west] at (0,1.8) {$r_1$: \bw{1100}};
\node[tag,anchor=west] at (0,42.2) {$r_3$: \bw{0101}};
\draw[wire] (up.output)--(34.3,11.8)|-(p.input 2);
\draw[wire] (lo.output)--(34.3,32.2)|-(q.input 1);
\node[tag] at (28.2,14.25) {$r_2$: \matchbit{10}{0}};
\node[tag] at (28.2,29.75) {$r_2$: \matchbit{00}{1}};
\draw[wire] (p.output)--(60.5,7.6)|-(v.input 1);
\draw[wire] (q.output)--(60.5,36.4)|-(v.input 2);
\node at (45.6,5.2) {$p$};
\node at (45.6,38.8) {$q$};
\node[tag] at (51.2,10.2) {$r_1$: \bw{1100}};
\node[tag] at (51.2,14.0) {$r_2$: \matchbit{10}{0}};
\node[tag] at (51.2,30.0) {$r_2$: \matchbit{00}{1}};
\node[tag] at (51.2,33.8) {$r_3$: \bw{0101}};
\draw[outgoing] (v.output)--(87.2,22);
\node at (79.0,19.4) {$v$};
\node[tag] at (79.0,24.65) {$r_2$: \matchbit{00}{0}};
\end{tikzpicture}%

\caption{Sparse fault lists on a reconvergent circuit. Each wire lists the root IDs and their four-pattern masks. The fault-free root values are \texttt{0000}. Only the underlined bit of $r_2$ survives both paths to $v$.}
\label{fig:deduction}
\end{figure}

Fig.~\ref{fig:deduction} shows why both the ID and the input matter. Root $r_2$ fans out with mask \texttt{1011}. AND gates controlled by $c$ and $d$ leave $\texttt{1010}$ and $\texttt{0011}$ on its two branches. Since the three roots are normally zero, the OR gates take the union of their input lists. This adds $r_1$ at $p$ and $r_3$ at $q$. At $v=p\land q$, the good inputs are $00$ on all four patterns. Only the mixed term remains. This yields the classical intersection $\mathcal L_v^{(i)}=\mathcal L_p^{(i)}\cap\mathcal L_q^{(i)}$. Root $r_2$ survives only on input~3 since $\texttt{1010}\land\texttt{0011}=\texttt{0010}$. Even though $r_1$ and $r_3$ can change opposite fanins on input~2, neither alone changes the output. With good inputs $01$, $10$ or $11$, the rule instead gives $x\land\neg w$, $w\land\neg x$ or $x\lor w$, respectively. These are the two set differences and the union.

\begin{algorithm}[!t]
\caption{Pattern-parallel deductive fault simulation}
\label{alg:sweep}
\begingroup
\fontsize{8.2pt}{9.05pt}\selectfont
\algrenewcommand\algorithmicindent{0.85em}
\setlength{\fboxsep}{1pt}
\begin{algorithmic}[1]
\Statex \textbf{Input}\enspace\parbox[t]{.86\linewidth}{$G$, good values $g[J]$, chunk $C$ and root masks $U$, matched-ER flag $\rho$}
\Statex \textbf{Output}\enspace $\Phi_r$ for every $r\in C$ \quad ($H_r$ if $\rho$, else $F_r$)
\MainStage{DeductiveSweep for one root chunk and pattern block}
\State Initialize empty lists and zero output masks
\State $\mathcal P\gets\{r\in C:U_r\ne0\}$
\While{$\mathcal P\ne\emptyset$}
  \State Remove the first gate $v$ in topological order from $\mathcal P$
  \State $P,Q\gets$ root ID sets of the fanins of $v$
  \SubStage{Deduce the effects arriving from upstream roots}
  \If{$v=h(p,q)$ and either list is nonempty}
    \State Compute $\partial_p h,\partial_q h,\partial_{pq}h$ from~\eqref{eq:deriv}
    \ForAll{$r\in P\cup Q$}
      \State $x\gets D_{p,r}$, \quad $w\gets D_{q,r}$ \Comment{Absent masks are zero}
      \If{$w=0$}
        \State $d\gets\partial_p h\land x$
      \ElsIf{$x=0$}
        \State $d\gets\partial_q h\land w$
      \Else
        \State $d\gets$ joint difference from~\eqref{eq:joint} with $x,w$
      \EndIf
      \State \textbf{if} $d\ne 0$ \textbf{then} store $(r,d)$ in $\mathcal D_v$
    \EndFor
  \ElsIf{$v$ is a buffer or inverter with input $p$}
    \State $\mathcal D_v\gets\mathcal D_p$
  \EndIf
  \SubStage{Inject the local root and collect observable effects}
  \State \textbf{if} $U_v\ne 0$ \textbf{then} insert $(v,U_v)$ in $\mathcal D_v$
  \If{$\mathcal D_v\ne\emptyset$}
    \State Add the output-reaching fanouts of $v$ to $\mathcal P$
  \EndIf
  \State \textbf{if} $v$ drives no primary output \textbf{then continue}
  \ForAll{$(r,d)\in\mathcal D_v$}
    \State \textbf{if} $\rho$ \textbf{then} $H_r\gets H_r\lor d$
    \State \textbf{else} store $(j,d)$ in $F_r$ for each output $j$ driven by $v$
  \EndFor
\EndWhile
\State \Return $H$ if $\rho$, else $F$
\end{algorithmic}
\endgroup
\end{algorithm}

\emph{How the lists are merged.}
Algorithm~\ref{alg:sweep} implements \textsc{DeductiveSweep} in Algorithm~\ref{alg:beads}. The set $\mathcal P$ initially contains only roots with a nonzero request mask. A gate enters the set when a fanin has a nonempty fault list. Taking the earliest gate in topological order ensures that both fanin lists are final, even at a reconvergence. An unvisited signal has an empty list, and $U_v=0$ outside the live roots. Let $P$ and $Q$ denote the root IDs on the two fanins of a gate. Each ID in $P\cup Q$ requires one evaluation. For IDs in $P\setminus Q$ or $Q\setminus P$, only the corresponding first-order term contributes. For IDs in $P\cap Q$, the gate combines both masks using~\eqref{eq:joint}. Only nonzero differences enter the output list.

A buffer or inverter passes its input list unchanged. Tied inputs use the same list on both sides of~\eqref{eq:joint}. If $v$ is itself a requested root, adding $(v,U_v)$ to the list preserves the effects of upstream roots. At primary output $j$ driven by $v$, each retained pair contributes the mask $D_{v,r}$ for output bit $j$. The collected masks $F_r$ give the output difference vector $F_{r,i}$ when read at position $i$, with zeros for missing outputs. For ER with matching current and reference outputs ($\rho=1$), only the OR $H_r$ of these masks is needed.

\emph{Returning to the two LACs.}
In Fig.~\ref{fig:fold}, the upper AND passes $U_r\land g_c=\texttt{1010}$. The lower AND yields $U_r\land g_d=\texttt{0000}$, removing $r$ from its list. The XOR therefore sees $r$ only on the upper branch. Had both branches flipped on the same input, their contributions would have canceled. The masks for $y_2,y_1,y_0$ are $\texttt{0000}$, $\texttt{1010}$ and $\texttt{1110}$. Reading the four columns gives $\texttt{011}$, $\texttt{001}$, $\texttt{011}$ and $\texttt{000}$, exactly the output flips needed in Fig.~\ref{fig:factor}.

\emph{Exactness and cost of a sweep.}
Fix $r$ and $i$. Before injection no signal differs in this scenario. At $r$ the difference is exactly $U_r[i]$. If the fanin masks give their true differences,~\eqref{eq:gate} evaluates the gate on its true faulty inputs. Equation~\eqref{eq:joint} produces the same bit, including at reconvergence. The unary rule preserves this invariant, and injection of a different ID cannot change it. Induction in topological order proves the projection property at every signal. Each bit position therefore reproduces classical fault-list deduction for its input.

Let $V_C$ be the gates visited in this block, $A_C$ the number of fanout edges examined and $K$ the number of output-mask operations. For fixed word width, chunk capacity and bitmap depth, the sweep costs
\begin{equation}
 O\!\left(|C|+|V_C|+A_C+
 \sum_{v\in V_C}\sum_{u\in\mathrm{FI}(v)}|\mathcal D_u|+K\right).
 \label{eq:sweepcost}
\end{equation}
The terms cover root initialization, gate visits, fanout updates, list merging and output collection. A gate can be reached along several edges but is processed at most once per chunk and block.

The cost of a word operation is independent of its population count. Sparse activation saves list work when an entire injection mask is empty. Masking saves downstream work once it clears the last bit of an entry on a branch. Low output observability alone gives no bound on how early this happens. On \ckt{div}, restricting injections to the flips actually requested by feasible LACs reduces binary gate merges from 452.4 to 288.0 million with pruning disabled (Table~\ref{tab:survivors}).

\subsubsection{Root-Level Metric Factorization}
\label{sec:metric}
The sweep identifies changed bits by root. It has no record of which LAC requested each flip. Decoding the same wide output for every LAC that requests a root flip would repeat the most expensive part of NMED scoring. BEADS decodes each affected root and input once, then uses $A_m$ to select the loss changes belonging to each LAC.

\begin{figure}[!htb]
\centering
\begin{tikzpicture}[x=1mm,y=-1mm,
  every node/.style={font=\rmfamily\fontsize{8.25}{8.9}\selectfont,
    inner sep=0pt,outer sep=0pt,text=black},
  num/.style={font=\ttfamily\bfseries\fontsize{8.35}{9}\selectfont},
  line/.style={line width=.38pt}]
\definecolor{active}{RGB}{0,0,165}
\path[use as bounding box] (0,0) rectangle (87,42);
\node[anchor=west] at (1,1.95) {Input};
\foreach \x/\i/\base/\bits/\newval/\dist in {
  34/1/7/011/4/3,43/2/1/001/0/1,52/3/4/011/7/3,61/4/4/000/4/0}{
  \node at (\x,1.95) {$\i$};
  \node at (\x,7.7) {$\base$};
  \node[num,text=active] at (\x,12.3) {\bits};
  \node at (\x,16.9) {$\newval$};
  \node[text=active] at (\x,22.45) {$\boldsymbol{\dist}$};}
\draw[line] (.65,4.6)--(65.4,4.6) (.65,19.45)--(65.4,19.45);
\node[anchor=west] at (1,7.7) {Original $y_i=z_i$};
\node[anchor=west] at (1,12.3) {Output flips $F_{r,i}$};
\node[anchor=west] at (1,16.9) {After flip $y_i\oplus F_{r,i}$};
\node[anchor=west] at (1,22.45) {Loss change $\delta_{r,i}$};
\draw[line] (66.65,7.5)--(68.25,7.5)--(68.25,22.45)--(66.65,22.45);
\node[align=center] at (77.65,15.05) {Decode\\once for $r$};
\draw[line] (.65,25.4)--(86.4,25.4);
\node at (6.55,28.2) {LAC};
\node at (20.2,28.2) {Mask $A_m$};
\node at (47.5,28.2) {Selected distances};
\node at (77,28.2) {Block loss};
\draw[line] (.65,30.65)--(86.4,30.65);
\foreach \y/\m/\mask/\a/\b/\c/\d/\loss in {34/a/1000/3/0/0/0/3,39.6/b/0110/0/1/3/0/{1+3=4}}{
  \node at (6.55,\y) {$\m$};
  \node[num,text=active] at (20.2,\y) {\mask};
  \foreach \x/\v in {34/\a,43/\b,52/\c,61/\d}{
    \ifnum\v=0 \node[text=black!50] at (\x,\y) {--};
    \else \node[text=active] at (\x,\y) {$\boldsymbol{\v}$};\fi}
  \draw[-{Latex[length=1.35mm,width=1.15mm]},line width=.43pt] (64,\y)--(68.7,\y);
  \node at (77,\y) {$\loss$};}
\end{tikzpicture}%

\caption{Scoring the two LACs from Fig.~\ref{fig:fold}. Each column is one input. The upper rows compute a shared distance for each root flip. The lower rows use $A_a$ and $A_b$ to select the distances for each alternative.}
\label{fig:factor}
\end{figure}

\emph{Recovering the two scores.}
Assume $G$ and $\acc$ agree on the sample. Fig.~\ref{fig:factor} starts with their outputs $(7,1,4,4)$. Applying the four difference vectors from the sweep gives $(4,0,7,4)$. For example, on input~1, $\texttt{111}\oplus\texttt{011}=\texttt{100}$ changes 7 to 4. The shared absolute distances are $(3,1,3,0)$.

The union $U_r$ alone cannot distinguish the two LACs. The mask from~\eqref{eq:root} recovers the output of each LAC,
\begin{equation}
 y_i^m =
 \begin{cases}
 y_i\oplus F_{r,i}, & A_m[i]=1,\\
 y_i, & A_m[i]=0 .
 \end{cases}
 \label{eq:recover}
\end{equation}
Thus $A_a=\texttt{1000}$ gives $(4,1,4,4)$ and $A_b=\texttt{0110}$ gives $(7,0,7,4)$. BEADS selects these positions directly in the shared distance row, avoiding both reconstructions. With no other flips in block~1,
\[
 L_a(J_1)=3,\qquad L_b(J_1)=1+3=4.
\]

\emph{Accounting for existing errors.}
In later ALS rounds a root flip can also repair an error. Let $e_i=\ell(y_i,z_i)$ be the loss of $G$ on input $i$. The signed loss change for root $r$ is
\begin{equation}
 \delta_{r,i}=\ell(y_i\oplus F_{r,i},z_i)-e_i .
 \label{eq:delta}
\end{equation}
When $F_{r,i}=0$, the correction is zero and BEADS skips decoding. On requested inputs, $\delta_{r,i}$ equals the root sensitivity in~\eqref{eq:sens}. For each LAC $m$ in the region, the exact block loss is
\begin{equation}
 L_m(J)=\sum_{i\in J}e_i+\sum_{i\in J} A_m[i]\,\delta_{r,i}.
 \label{eq:factor}
\end{equation}
BEADS sums the ranking keys $e_i$ once per block to obtain $L_G(J)$. Each selected correction replaces $e_i$ by the loss after the flip, as required by~\eqref{eq:recover}. A flip that reduces the loss gives a negative correction.

\subsubsection{Updating the Live Set}
\label{sec:stop}
Each score determines whether its LAC can request a flip in the next block via~\eqref{eq:request}. Two LACs may share every subsequent root flip and still cross the budget at different times. BEADS therefore tests each cumulative loss separately.

With $B=4$ units of absolute distance, both LACs survive block~1. In block~2, suppose only one input induces a root flip. On that input $a=b=1$, $c=d=0$, and either replacement sets its own target to zero. Both masks select this input. BEADS propagates the root flip and decodes the output change from 1 to 0 just once. It adds 1 to each total, retaining $m_a$ ($3+1=4$) and rejecting $m_b$ ($4+1=5$).

After $t$ blocks, the accumulated loss satisfies
\begin{equation}
 L_m^{(t)}=\sum_{j=1}^{t} L_m(J_j)\le L_m .
 \label{eq:stop}
\end{equation}
Each block contributes a nonnegative loss even if some corrections are negative. Thus $L_m^{(t)}>B$ certifies infeasibility, while equality keeps $m$ live. BEADS omits rejected LACs from~\eqref{eq:union} in the next block.

Suppose $m_a$ stays inactive in blocks 3--19 and flips $a$ once in block~20 with $b=0$. The AND masks this flip. Thus $U_r=0$ throughout the remaining blocks. BEADS scores $m_a$ on all 10,240 inputs without further propagation from $r$. Its final NMED is $4/(10{,}240\cdot 7)$ by~\eqref{eq:loss}.

\subsection{Implementation Details}
BEADS uses a local ID for each root in a chunk. Gates track these IDs during propagation, while each LAC retains its own request mask $A_m$ and cumulative loss for scoring.

\emph{Finding active roots at a gate.}
A chunk contains up to 128 roots. Two 64-bit words index the roots present in a gate's fault list. Each set bit identifies a root and selects its 512-bit mask, whose bits correspond to input patterns. Bitwise operations on the two fanin bitmaps identify the roots unique to each input and those common to both. BEADS visits only set bits and recycles a gate's storage after its last active fanout reads it.

\emph{Keeping the traversal small.}
To group roots with overlapping cones, BEADS sorts them by their highest and lowest reachable output indices, then by output count, level, and node ID. After the first block it repacks roots that still have live LACs, preserving all accumulated losses. Each new chunk processes the remaining blocks in order. A hierarchical bitmap represents $\mathcal P$. Setting the same gate bit twice leaves a single entry. The lowest set bit identifies the next gate because gate IDs follow topological order. A gate with an empty output list adds no fanouts.

\emph{Recovering individual losses.}
The metric determines what a root must retain for its LACs. For ER with matching reference outputs, each LAC counts the set bits in $A_m\land H_r$. With prior errors, the decoder detects transitions between zero and nonzero counts of mismatched output bits. For NMHD, it distinguishes newly incorrect bits from repaired bits at each output. For NMED, it reconstructs the changed output once per affected input and root. Each LAC uses $A_m$ to select its corrections. Separate 192-bit sums of increases and decreases support outputs up to 128 bits.

\section{Experimental Evaluation}
\label{sec:exp}
How much of the candidate--pattern matrix can BEADS avoid, and how much does it cost to evaluate what remains? We first time the complete estimator on fixed batches. We then change the pattern order while holding the simulator fixed, and change the simulator while holding the evaluated pairs fixed. Finally, we test whether the savings persist when ALS reuses information across rounds.

\subsection{Single-Query Performance of Exact Estimators}
\label{sec:exact}

\begin{table}[!b]
\centering
\caption{Single-query batches on six EPFL arithmetic circuits. Each gate contributes eight LACs.}
\label{tab:batch}
\footnotesize
\setlength{\tabcolsep}{3pt}
\renewcommand{\arraystretch}{1.08}
\begin{tabular*}{\columnwidth}{@{\extracolsep{\fill}}lrrr@{}}
\toprule
Circuit & Gates & POs & LACs\\
\midrule
\ckt{sin} & 5,416 & 25 & 43,328 \\
\ckt{square} & 18,485 & 128 & 147,880 \\
\ckt{sqrt} & 24,618 & 64 & 196,944 \\
\ckt{multiplier} & 27,062 & 128 & 216,496 \\
\ckt{log2} & 32,060 & 32 & 256,480 \\
\ckt{div} & 57,247 & 128 & 457,976 \\
\bottomrule
\end{tabular*}
\end{table}

\emph{Workloads.} The six EPFL arithmetic circuits~\cite{amaru2015epfl} in Table~\ref{tab:batch} cover batches of 43,328 to 457,976 LACs. We use native BLIF netlists, 10,240 uniform random patterns (seed 199608224) and a 1\% budget for each metric unless specified otherwise. Each gate has eight candidates. One replaces it by its majority value on the first 512 patterns. For the other seven, we sample up to 64 earlier signals, consider both polarities and favor small nonzero Hamming distances on those same patterns. All estimators see the same candidates. Generation precedes ranking, so the original first block can favor the candidates it helped generate.

\emph{What a query costs.} We use single-threaded C++20 implementations with AVX-512 on a Xeon Platinum 8358P. Unless indicated otherwise, each timing is the median CPU time of three single-threaded runs pinned to physical cores on this host. Starting from common circuit values and a fixed batch, we charge each estimator for setup, cut construction, propagation and scoring. BEADS also pays for ranking, repacking and the repeated circuit simulation whenever the sample order changes. Candidate generation and validation are outside the query timer. All methods share the same integer threshold, including for NMED on wide outputs.

\begin{figure*}[!t]
\centering
\includegraphics[width=.99\textwidth]{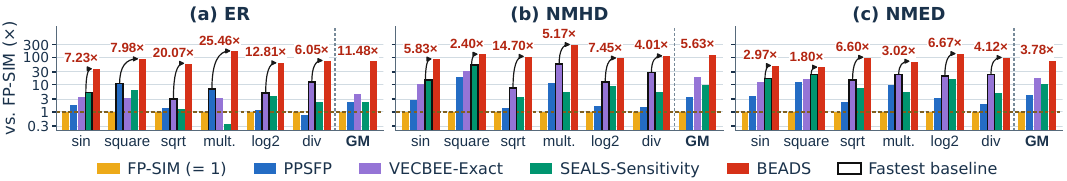}
\caption{Single-query performance at a 1\% budget on 10,240 inputs. Each time is the median CPU time over three trials and includes cut construction where applicable. Bars show $T_{\text{FP-SIM}}/T_{\mathrm{method}}$ on a log scale. Arrows connect the fastest baseline (black outline) to BEADS. Red labels show the speedup over that baseline. GM takes geometric means of the bar ratios and the labeled speedups separately across the six circuits.}
\label{fig:single}
\end{figure*}

\subsubsection{What does BEADS save before any errors exist?}
Initially all ranking keys are zero, so BEADS retains the original pattern order. This lets us examine how much work the estimator saves on the pairs it must evaluate. Fig.~\ref{fig:single} compares BEADS with four exact estimators on the same 18 batches. Each baseline pays for its own setup and cut construction where applicable.

Two baselines use the same rejection test as BEADS every 512 patterns. PPSFP packs patterns for one LAC and skips blocks without activation. FP-SIM packs independent LACs for one pattern, assigning a separate bit to each. The other two share target responses. VECBEE-Exact~\cite{su2022vecbee} uses one-cuts without a depth limit. SEALS-Sensitivity implements the scalar loss change of SEALS~\cite{meng2022seals} using exact disjoint-cut responses~\cite{dai2025dual}. We omit the candidate filters and partial-difference matrix of the synthesis flow.

VECBEE-Exact was the fastest baseline on 11 queries, SEALS-Sensitivity on 5 and PPSFP on 2. BEADS was faster than all four baselines on every query. For each query, we divide the lowest baseline median by the BEADS median. Taking the geometric mean of these six ratios per metric gives \initialER{} for ER, \initialNMHD{} for NMHD and \initialNMED{} for NMED (Fig.~\ref{fig:single}).

PPSFP and BEADS reject the same LACs at the same block boundaries, holding the number of evaluated pairs fixed. On \ckt{square} and \ckt{multiplier} under ER, BEADS took 0.112 and 0.155\,s, respectively, compared with 0.892 and 3.94\,s for PPSFP. The difference therefore reflects the work required to evaluate those pairs.

\begin{table}[!t]
\centering
\caption{Full BEADS on fixed synthesis states. Times are geometric means of median CPU seconds. Gain is the geometric mean of the faster CPM time divided by BEADS time within each state.}
\label{tab:states}
\footnotesize
\setlength{\tabcolsep}{2pt}
\begin{tabular*}{\columnwidth}{@{\extracolsep{\fill}}lrrrrr@{}}
\toprule
Stage & States & VECBEE & Sensitivity & \beads{} & Gain\\
\midrule
Initial & 5 & 2.865 & 3.047 & 0.473 & \gain{4.17}\\
Middle & 14 & 2.687 & 2.139 & 0.363 & \gain{4.39}\\
Late & 21 & 1.101 & 0.931 & 0.078 & \gain{8.96}\\
\midrule
All & 40 & 1.695 & 1.445 & 0.167 & \gain{6.35}\\
\bottomrule
\end{tabular*}
\end{table}

\subsubsection{How does the comparison change as ALS consumes its budget?}
Existing errors give ranking a signal, but they also give a LAC opportunities to repair the circuit. We therefore freeze 40 queries from five synthesis trajectories and evaluate each with full BEADS, VECBEE-Exact and SEALS-Sensitivity. We use \ckt{sin} under all three metrics and \ckt{square} and \ckt{multiplier} under NMHD. Each trajectory starts with a fresh batch and generates new candidates after each edit.

We measure progress by current loss divided by budget. In addition to the five initial states, we select the states closest to 20\%, 50\% and 75\% usage before each trajectory first reaches 80\%, counting duplicates once. This yields 14 middle states. From the remaining interval we take the first, middle and last states, plus both quartiles for \ckt{sin}. These 21 late states include queries with no feasible edit. Each state has equal weight in the geometric mean. The five initial queries use the synthesis generator's round-specific seed and are separate from Fig.~\ref{fig:single}.

BEADS was faster than both CPM estimators in every state (Table~\ref{tab:states}). Against the faster CPM estimator per state, the geometric mean speedup rose from \gain{4.17} initially to \gain{8.96} late in synthesis. Excluding the five terminal states still gives \gain{8.86} over the 16 late states with at least one feasible LAC. States along each of the five trajectories share circuit history. Circuit size and candidate feasibility also change across rounds. We isolate the effect of order within each state in Section~\ref{sec:ablate}.

\emph{Exactness.} Feasibility decisions and integer losses of feasible LACs agreed with all four baseline records on the 3,957,312 initial candidate--metric pairs. Across the 40 synthesis states, we checked all 3,164,680 candidates against unpruned evaluation. The three estimators agreed on feasibility, every feasible score and the selected edit, including when to stop.

\begin{table}[!t]
\centering
\caption{Response demand and propagation storage on the initial batches. Unused counts target--pattern responses that no LAC requests before pruning. Memory columns give NMED megabytes. Cap. includes reserved empty slots.}
\label{tab:mem}
\footnotesize
\setlength{\tabcolsep}{2pt}
\begin{tabular*}{\columnwidth}{@{\extracolsep{\fill}}lrrrrr@{}}
\toprule
& Unused & CPM & \multicolumn{2}{c}{\beads{}} & CPM / \beads{} \\
\cmidrule(lr){4-5}
Circuit & (\%) & Live & Live & Cap. & Cap. ratio \\
\midrule
\ckt{sin} & 55.8 & 8.13 & 1.59 & 3.06 & \gain{2.65} \\ 
\ckt{square} & 36.7 & 74.72 & 0.25 & 4.14 & \gain{18.03} \\ 
\ckt{sqrt} & 16.3 & 36.02 & 2.05 & 2.11 & \gain{17.10} \\ 
\ckt{multiplier} & 32.6 & 112.45 & 0.51 & 5.24 & \gain{21.45} \\ 
\ckt{log2} & 56.6 & 63.42 & 5.64 & 10.26 & \gain{6.18} \\ 
\ckt{div} & 35.7 & 162.07 & 1.10 & 4.16 & \gain{38.94} \\ 
\bottomrule
\end{tabular*}
\end{table}

\subsubsection{How much response storage is useful?}
The unused bars in Fig.~\ref{fig:problem}(a) represent a target and pattern for which no candidate activates. We count such entries by setting $\mathcal A_t=\mathcal M$ in~\eqref{eq:request}, so early rejection cannot inflate the count. Between 16.3\% and 56.6\% of responses have no direct request (Table~\ref{tab:mem}). A CPM may still need a response to derive one for an upstream target. Moreover, on \ckt{div}, 35.7\% of individual entries lack a request, yet only 905 of 1,144,940 target--block masks are entirely empty. Counting unused bits alone would overstate how many word operations can be skipped.

For NMED, the disjoint-cut CPM stores a mask for each reachable node--output pair plus local differences. BEADS retains nonzero root masks and their ID bitmaps until the last use. We include chunk and FFR buffers and report allocated slot capacity separately from live data. Both counts exclude common netlist and candidate data, cuts and other scratch space. The geometric mean ratio of CPM bytes to BEADS capacity is \gain{12.71}. For ER with matching outputs, CPM can combine all outputs into one mask per node. The ratio then falls to \gain{0.63}. Reserving slots for 128 roots can cost more than storing those compact ER responses.

\subsection{Ablation Study}
\label{sec:ablate}
A change of order saves time only if shorter candidate lifetimes eliminate enough shared requests to pay for ranking. Conversely, sharing a root flip can save work even if every candidate remains live. We test these mechanisms separately.

\subsubsection{Error-First Pattern Ranking}
\label{sec:new}
In an unpruned pass over the 21 late states, we recorded the correction in~\eqref{eq:matrix} for 15.13 billion pairs. On patterns with positive current loss, 71.9\% of pairs preserved that loss exactly and 0.9\% reduced it. Thus high-loss inputs often consume a candidate's remaining margin early. The reductions also explain why the ranking key alone cannot justify rejection.

\begin{figure*}[!t]
\centering
\includegraphics[width=.99\textwidth]{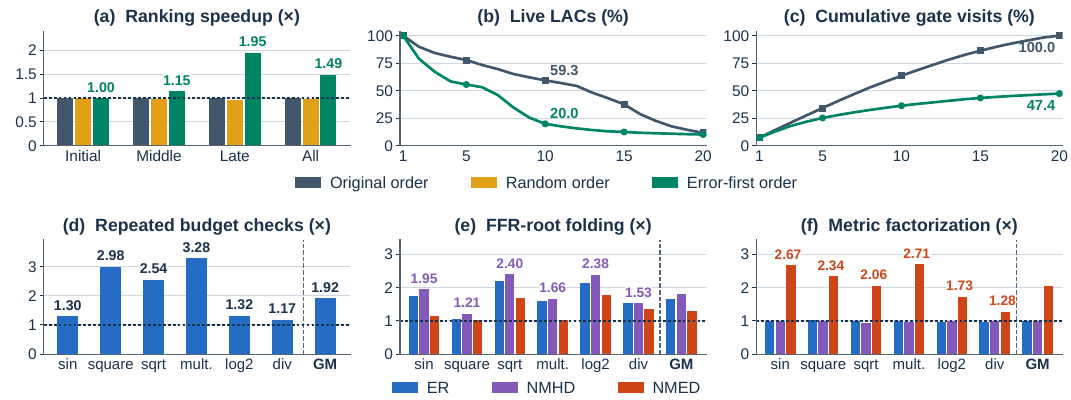}
\caption{Ablation study. (a) Speedup over the original order at each synthesis stage. (b)--(c) The horizontal axis counts pattern blocks in the 21 late states. Panel (b) averages the fraction of LACs entering each block. Panel (c) normalizes cumulative gate visits by the original order's final count in each state. (d) Repeated checks versus a single early check for ER. (e) Folding versus propagation by target. (f) Shared versus per-LAC decoding after folding. Labels in (e) and (f) highlight NMHD and NMED, respectively. Ratios use geometric means. The dashed horizontal line denotes equal time.}
\label{fig:rankwork}
\end{figure*}

\emph{Which work disappears?} We disable ranking by retaining the original order and add a random permutation as a control for repacking. All three runs use identical blocks when the current outputs match the reference. After warm-up, we randomize the order of the three configurations in each of five trials, drawing a fresh permutation per trial. Median times include all reordering costs. We collect work counts separately. Each block entered by a LAC represents 512 evaluated pairs. A root request is one set bit in $U_r$, counted once regardless of how many LACs need it. A visit is one gate evaluation per chunk and block.

The speedup from ranking grows from \gain{1.00} initially to \gain{1.15} in the middle and \gain{1.95} late in synthesis (Fig.~\ref{fig:rankwork}(a)). On the 21 late states, ranking reduced the mean lifetime from 10.98 to 6.69 blocks. We average lifetimes within each query and give all queries equal weight. By block 10 only 20.0\% of candidates remained on average, compared with 59.3\% without ranking (Fig.~\ref{fig:rankwork}(b)--(c)). Fewer live candidates issued fewer requests, leaving 56.6\% of the original root flips and 47.4\% of the gate visits. Ranking was faster in 19 of these 21 states. Its geometric mean speedup was \gain{1.94} on the 16 nonterminal late states and \gain{1.49} across all 40 states.

\emph{Could repacking explain these results?} With rejection disabled, ranking preserved the number of root requests in all 40 states and retained 99.7\% of late-stage gate visits. Random order with rejection retained 99.9\%. The large reduction occurred only when the order brought losses forward and the estimator could act on them.

\subsubsection{Checking the budget throughout the query}
We replace the repeated check in~\eqref{eq:stop} by one after the first block and a final check after all inputs. Both configurations repack the surviving roots after the first block. On \ckt{sqrt}, 175,407 LACs pass the first check, but only 83,456 qualify. Repeated checks eliminate 44.6\% of the candidate--block evaluations relative to the single screen and reduce query time from 4.82 to 1.90\,s. On \ckt{div}, 363,504 of 412,665 first-block survivors qualify. There, repeated checks eliminate only 8.2\% of evaluations. Across the six ER queries, the geometric mean speedup is \gain{1.92} (Fig.~\ref{fig:rankwork}(d)).

\subsubsection{Sharing propagation and scoring}
To hold the pair count fixed, we use the same order and repeated checks in three configurations. The first propagates one fault per activated target. The second folds faults at FFR roots but decodes outputs separately for each LAC. The third shares the loss change at each root as well. We rotate their order and run the single-screen control in the same experiment. All configurations give identical feasible sets and scores. These trials are independent of the baseline comparison in Fig.~\ref{fig:single}.

Folding reduced runtime on all 18 queries (Fig.~\ref{fig:rankwork}(e)). Its geometric mean gains were \gain{1.66}, \gain{1.80} and \gain{1.30} for ER, NMHD and NMED. On \ckt{sqrt} under NMHD, folding reduced time from 8.97 to 3.73\,s. The same change gave only \gain{1.03} on \ckt{square} under NMED, where decoding the 128-bit output for each LAC remained expensive.

Metric factorization addresses that cost (Fig.~\ref{fig:rankwork}(f)). On \ckt{square}, both folded configurations performed 41.8 million binary gate merges. Sharing the loss change reduced query time from 5.96 to 2.55\,s without eliminating a single merge. The geometric mean gain for NMED was \gain{2.06}. For ER and NMHD the corresponding ratios were \gain{1.00} and \gain{0.99}. A bit count is already inexpensive on these initial queries.

\subsection{Case Studies}
\label{sec:cases}

\begin{table}[!t]
\centering
\caption{All feasible LACs at 1\% ER, with no pruning. Both methods score every pair. CPM receives the cuts for free. Merge counts are in millions. Times are median CPU seconds.}
\label{tab:survivors}
\fontsize{7.3}{9.1}\selectfont
\setlength{\tabcolsep}{1.3pt}
\begin{tabular*}{\columnwidth}{@{\extracolsep{\fill}}lrrrrrrr@{}}
\toprule
 & & \multicolumn{3}{c}{Gate merges} & \multicolumn{2}{c}{Time (s)} & \\
\cmidrule(lr){3-5}\cmidrule(lr){6-7}
Circuit & LACs & Forced & Actual & Saved & CPM & \beads{} & Gain\\
\midrule
\ckt{sin} & 7,992 & 19.4 & 14.2 & 26.7\% & 0.559 & 0.085 & \gain{6.58} \\
\ckt{square} & 53 & 0.199 & 0.105 & 47.5\% & 0.0241 & 0.00566 & \gain{4.26} \\
\ckt{sqrt} & 83,456 & 137.6 & 102.4 & 25.5\% & 14.5 & 0.724 & \gain{19.98} \\
\ckt{log2} & 73,252 & 469.4 & 349.8 & 25.5\% & 14.3 & 2.43 & \gain{5.89} \\
\ckt{div} & 363,504 & 452.4 & 288.0 & 36.4\% & 37.7 & 3.45 & \gain{10.93} \\
\bottomrule
\end{tabular*}
\end{table}

\subsubsection{What remains after a perfect feasibility screen?}
\label{sec:survivors}
The divider in Section~I illustrates the limit of screening. Even a perfect screen retains 363,504 LACs. We give both methods only the feasible candidates on each of five circuits, exclude screening time and disable BEADS rejection. We also supply disjoint-cut CPM with precomputed cuts for the retained targets' fanout cones. BEADS pays its full setup cost. Both methods score all 528,257 candidates on all 10,240 inputs and return identical losses.

Table~\ref{tab:survivors} holds the pair count fixed. BEADS is faster on all five circuits, by a geometric mean of \gain{8.15}. On \ckt{div}, the same 3.72 billion pairs take 3.45\,s with BEADS and 37.69\,s with CPM. The difference persists with no opportunity for early rejection and no cut construction charged to CPM.

To measure the contribution of sparse activation, we force each retained root to flip on every pattern and still use each LAC's true mask in scoring. We compare this with injecting only the flips requested in~\eqref{eq:union}. A merge processes a root at a binary gate in one block. With masking enabled in both runs, restricting requests on \ckt{div} reduces merges from 452.4 to 288.0 million. The reduction reaches 47.5\% on \ckt{square}, where 52 of the 53 feasible LACs have low activation alone.

\begin{figure}[!t]
\centering
\includegraphics[width=.96\columnwidth]{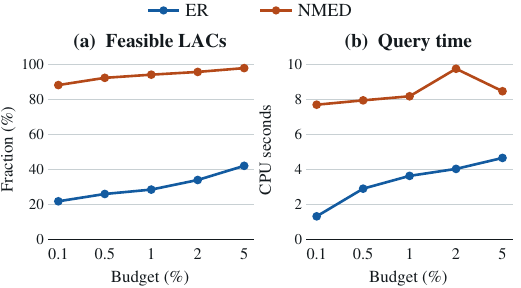}
\caption{Effect of the error budget on \ckt{log2}. The same initial batch is evaluated at five budgets. Each point in (b) is the median of three complete queries.}
\label{fig:budget}
\end{figure}

\subsubsection{When is the survivor count misleading?}
At 1\% ER, \ckt{div} retains 79.4\% of its LACs and \ckt{log2} retains 28.6\%. Despite nearly five times as many feasible LACs, \ckt{div} requires 360 million merges versus 537 million on \ckt{log2}. In the former, 21.0\% of merges produce an empty mask and stop that root on the branch, compared with 9.9\% in the latter.

The metric also affects which work dominates. As the ER budget on \ckt{log2} rises from 0.1\% to 5\%, the feasible fraction rises from 21.9\% to 42.1\% and time from 1.33 to 4.67\,s (Fig.~\ref{fig:budget}). For NMED, 88.3\% already qualify at 0.1\%. The query takes 7.71\,s there and 8.48\,s at 5\%, with a higher intermediate value at 2\%. Small numerical changes can survive even a tight NMED budget.

\subsubsection{When does a shorter sweep fail to save time?}
On the five late \ckt{sin} states per metric, ranking gave geometric mean speedups of \gain{3.40} for ER and \gain{2.43} for NMHD, but only \gain{1.02} for NMED. In the terminal NMED query, just 776 LACs remained. Although ranking eliminated 17.8\% of gate visits, preparing the new order cost 2.27\,ms and query time rose from 4.13 to 5.58\,ms. Reordering depends on the entire sample even when few candidates remain.

\subsection{End-to-End Greedy ALS}
\label{sec:flow}

\subsubsection{Can BEADS still help when CPM reuses work across rounds?}
Restricting targets changes which edits ALS can choose. To separate this effect from evaluation speed, we cross two target policies with two exact evaluators. Within each policy the comparison fixes the candidate pool and the resulting edits. Across policies we report both time and circuit quality.

\emph{Target policies.} Full considers every target each round. Dual implements the fixed dual-phase policy of Dai \emph{et al.}~\cite{dai2025dual,dai2026dual} in our common driver. A comprehensive scan ranks the remaining targets by their minimum candidate loss and retains up to 150 for at most 50 incremental rounds. We remap retained targets after each edit and return to a full scan if the restricted pool yields no feasible edit. For these comprehensive scans only, BEADS completes even infeasible scores so that the ranking uses exact minima. We evaluate the fixed policy without DP-SA or technology mapping.

\emph{Evaluators.} Under both policies the CPM implementation caches disjoint cuts. After an edit it remaps cuts whose downstream topology is unchanged, rebuilds affected cuts as needed and computes current responses for the requested targets and their dependencies. The second evaluator is complete BEADS. For example, the dual-phase CPM run on \ckt{square} reused 9,899 cuts over 19 restricted rounds. Both methods generate candidates before filtering targets, and we charge both for this work.

\begin{table}[!t]
\centering
\caption{End-to-end ALS at 1\%. Each row fixes target selection and uses the same edits for both evaluators. Times are median CPU seconds. Gain divides CPM time by BEADS time. Error is the final sampled metric in percent.}
\label{tab:dual}
\fontsize{7.7}{9.6}\selectfont
\setlength{\tabcolsep}{1.4pt}
\begin{tabular*}{\columnwidth}{@{\extracolsep{\fill}}llrrrrr@{}}
\toprule
Metric & Pool & CPM & \beads{} & Gain & Gates & Error (\%)\\
\midrule
\multicolumn{7}{l}{\ckt{sin}, 60 edits from 5,416 gates}\\
ER & Full & 89.41 & 4.08 & \gain{21.94} & 4,845 & 0.99609\\
& Dual & 5.05 & 2.15 & \gain{2.35} & 5,105 & 0.18555\\
NMHD & Full & 49.30 & 6.87 & \gain{7.17} & 4,320 & 0.98555\\
& Dual & 4.58 & 2.22 & \gain{2.06} & 5,101 & 0.01445\\
NMED & Full & 113.91 & 34.32 & \gain{3.32} & 3,661 & 0.01707\\
& Dual & 6.56 & 2.75 & \gain{2.38} & 4,653 & $2.95\cdot10^{-7}$\\
\midrule
\multicolumn{7}{l}{\ckt{square}, 20 edits from 18,485 gates}\\
NMHD & Full & 55.35 & 16.12 & \gain{3.43} & 18,459 & 0.99449\\
& Dual & 5.40 & 2.86 & \gain{1.89} & 18,454 & 0.57503\\
\bottomrule
\end{tabular*}
\end{table}

\emph{Protocol.} We use the same 10,240 patterns throughout a flow, regenerating LACs in each round. We select the feasible edit with the largest estimated gate saving from its maximum fanout-free cone divided by $E_m+10^{-4}$. We commit it, compact the circuit and verify the new loss by direct simulation. The timer covers loading through verification of the last edit, including target selection and cut maintenance. We exclude audit checksums and report the median of three runs with rotated execution order.

\subsubsection{Evaluation speed at fixed circuit quality}
Within every row of Table~\ref{tab:dual}, candidate and score checksums agreed in every round and both evaluators selected identical edits. With all targets available, the flow speedup ranges from \gain{3.32} to \gain{21.94}. Under Dual, replacing incremental CPM by BEADS speeds up the four flows by \gain{1.89}--\gain{2.38}, with a geometric mean of \gain{2.16}. In the restricted rounds on \ckt{square}, CPM actually spends 0.475\,s on evaluation versus 0.497\,s for BEADS in aggregate. The full scan accounts for the benefit on this workload.

On \ckt{sin}, each dual-phase run has 58 restricted rounds. Their mean batch size ranges from 279 to 409 LACs across metrics. Compared with a control that preserves the original order, ranking increases total dual-phase runtime by 4.3--5.5\%. Under Full on the same circuit, ranking speeds up synthesis by \gain{1.74}, \gain{1.53} and \gain{1.09} for ER, NMHD and NMED. The cost of arranging all patterns matters most when target selection has already removed most rows.

\subsubsection{Search outcomes at a fixed edit count}
On \ckt{sin} under ER, full-pool BEADS finishes in 4.08\,s versus 5.05\,s for dual-phase CPM and leaves 260 fewer gates. Under NMED, dual-phase CPM is faster (6.56 versus 34.32\,s) but leaves 992 more gates and incurs less error. On \ckt{square}, Dual leaves five fewer gates and lower error. Thus target selection can improve or degrade the result at a fixed edit count. Only comparisons within a policy isolate the evaluator.

As an additional exactness check, we replayed 101 committed edits from 17 circuit--metric trajectories at 1\% ER or NMHD and 0.5\% NMED. Across 17,283,632 candidates, the feasibility and feasible-loss records matched the archived exact runs. BEADS selected the same edits as PPSFP and disjoint-cut CPM in every round. Direct simulation confirmed each committed loss.

\section{Conclusion and Future Work}
A LAC whose effect disappears leaves the current loss unchanged on that input. BEADS uses this fact both to expose budget violations early and to stop propagation locally. On late synthesis states, ranking removed 52.6\% of gate visits. Even when every candidate needed the full sample, injecting only requested root flips eliminated 25.5--47.5\% of gate merges relative to unconditional injection. With fixed dual-phase target selection, BEADS sped up synthesis by a geometric mean of \gain{2.16}, although small batches did not always repay the cost of ranking. A natural next step is to decide when to retain the original order using the batch size and current loss distribution.

For maximum-error constraints, a running maximum could support simulation-based pruning before SAT certification in SimALS~\cite{meng2026simals}. For wide numerical outputs, we plan to compare decoding affected lanes with bit-sliced subtraction and weighted population counts~\cite{rinfret2001bits}.

\IEEEtriggeratref{19}

\begingroup
\raggedright

\endgroup

\begin{thebibliography}{10}
\providecommand{\url}[1]{#1}
\csname url@samestyle\endcsname
\providecommand{\newblock}{\relax}
\providecommand{\bibinfo}[2]{#2}
\providecommand{\BIBentrySTDinterwordspacing}{\spaceskip=0pt\relax}
\providecommand{\BIBentryALTinterwordstretchfactor}{4}
\providecommand{\BIBentryALTinterwordspacing}{\spaceskip=\fontdimen2\font plus
\BIBentryALTinterwordstretchfactor\fontdimen3\font minus
  \fontdimen4\font\relax}
\providecommand{\BIBforeignlanguage}[2]{{%
\expandafter\ifx\csname l@#1\endcsname\relax
\typeout{** WARNING: IEEEtran.bst: No hyphenation pattern has been}%
\typeout{** loaded for the language `#1'. Using the pattern for}%
\typeout{** the default language instead.}%
\else
\language=\csname l@#1\endcsname
\fi
#2}}
\providecommand{\BIBdecl}{\relax}
\BIBdecl

\bibitem{scarabottolo2020als}
I.~Scarabottolo, G.~Ansaloni, G.~A. Constantinides, L.~Pozzi, and S.~Reda,
  ``Approximate logic synthesis: A survey,'' \emph{Proc. IEEE}, vol. 108,
  no.~12, pp. 2195--2213, Dec. 2020.

\bibitem{jiang2017review}
H.~Jiang, F.~J.~H. Santiago, H.~Mo, L.~Liu, and J.~Han, ``Approximate
  arithmetic circuits: A survey, characterization, and recent applications,''
  \emph{Proc. IEEE}, vol. 108, no.~12, pp. 2108--2135, Dec. 2020.

\bibitem{su2018cpm}
S.~Su, Y.~Wu, and W.~Qian, ``Efficient batch statistical error estimation for
  iterative multi-level approximate logic synthesis,'' in \emph{Proc. ACM/IEEE
  Design Autom. Conf. (DAC)}, 2018, pp. 54:1--54:6.

\bibitem{su2022vecbee}
S.~Su, C.~Meng, F.~Yang, X.~Shen, L.~Ni, W.~Wu, Z.~Wu, J.~Zhao, and W.~Qian,
  ``{VECBEE}: A versatile efficiency--accuracy configurable batch error
  estimation method for greedy approximate logic synthesis,'' \emph{IEEE Trans.
  Comput.-Aided Design Integr. Circuits Syst.}, vol.~41, no.~11, pp.
  5085--5099, Nov. 2022.

\bibitem{meng2022seals}
C.~Meng, X.~Wang, J.~Sun, S.~Tao, W.~Wu, Z.~Wu, L.~Ni, X.~Shen, J.~Zhao, and
  W.~Qian, ``{SEALS}: Sensitivity-driven efficient approximate logic
  synthesis,'' in \emph{Proc. ACM/IEEE Design Autom. Conf. (DAC)}, 2022, pp.
  439--444.

\bibitem{meng2025resubals}
C.~Meng, A.~Mishchenko, W.~Qian, and G.~{De Micheli}, ``Efficient
  resubstitution-based approximate logic synthesis,'' \emph{IEEE Trans.
  Comput.-Aided Design Integr. Circuits Syst.}, vol.~44, no.~6, pp. 2040--2053,
  Jun. 2025.

\bibitem{dai2025dual}
R.~Dai, X.~Wang, W.~Liang, X.~Shen, M.~Xu, L.~Ni, G.~Li, and W.~Qian,
  ``Efficient approximate logic synthesis with dual-phase iterative
  framework,'' in \emph{Proc. Design, Autom. Test Eur. Conf. Exhib. (DATE)},
  2025, pp. 1--6.

\bibitem{dai2026dual}
R.~Dai, W.~Liang, X.~Shen, M.~Xu, L.~Ni, G.~Li, and W.~Qian, ``A dual-phase
  iterative framework for efficient approximate logic synthesis,'' \emph{IEEE
  Trans. Comput.-Aided Design Integr. Circuits Syst.}, 2026, doi:
  10.1109/TCAD.2026.3738969.

\bibitem{meng2026simals}
C.~Meng, W.~Qian, and G.~{De Micheli}, ``Simulation-guided approximate logic
  synthesis under the maximum error constraint,'' \emph{IEEE Trans.
  Comput.-Aided Design Integr. Circuits Syst.}, 2026, doi:
  10.1109/TCAD.2026.3654911.

\bibitem{armstrong1972deductive}
D.~B. Armstrong, ``A deductive method for simulating faults in logic
  circuits,'' \emph{IEEE Trans. Comput.}, vol. C-21, no.~5, pp. 464--471, May
  1972.

\bibitem{wu2016exapprox}
Y.~Wu and W.~Qian, ``An efficient method for multi-level approximate logic
  synthesis under error rate constraint,'' in \emph{Proc. ACM/IEEE Design
  Autom. Conf. (DAC)}, 2016, pp. 128:1--128:6.

\bibitem{venkataramani2013sasimi}
S.~Venkataramani, K.~Roy, and A.~Raghunathan, ``Substitute-and-simplify: A
  unified design paradigm for approximate and quality configurable circuits,''
  in \emph{Proc. Design, Autom. Test Eur. Conf. Exhib. (DATE)}, 2013, pp.
  1367--1372.

\bibitem{wu2020alfans}
Y.~Wu and W.~Qian, ``{ALFANS}: Multilevel approximate logic synthesis framework
  by approximate node simplification,'' \emph{IEEE Trans. Comput.-Aided Design
  Integr. Circuits Syst.}, vol.~39, no.~7, pp. 1470--1483, Jul. 2020.

\bibitem{meng2020alsrac}
C.~Meng, W.~Qian, and A.~Mishchenko, ``{ALSRAC}: Approximate logic synthesis by
  resubstitution with approximate care set,'' in \emph{Proc. ACM/IEEE Design
  Autom. Conf. (DAC)}, 2020, pp. 1--6.

\bibitem{wang2024accals2}
X.~Wang, X.~Zhou, S.~Han, R.~Dai, X.~Shen, M.~Xu, L.~Ni, W.~Wu, and W.~Qian,
  ``{AccALS} 2.0: Accelerating approximate logic synthesis by simultaneous
  selection of multiple local approximate changes,'' \emph{IEEE Trans.
  Comput.-Aided Design Integr. Circuits Syst.}, vol.~44, no.~5, pp. 1620--1633,
  May 2025.

\bibitem{sun2026eals}
B.~Sun, J.~Mu, J.~Zhang, R.~Zhang, Z.~Chao, J.~Ye, and H.~Li, ``{E-ALS}:
  Approximation-potential-aware e-graph rewriting for approximate logic
  synthesis,'' in \emph{Proc. IEEE/ACM Int. Conf. Comput.-Aided Design
  (ICCAD)}, 2026, pp. 1--9.

\bibitem{rivera2026ml}
K.~Rivera-Solano, L.~G. Le{\'o}n-Vega, E.~{Carvajal Barboza}, and
  J.~Castro-God{\'i}nez, ``Machine learning-based error estimation for
  efficient approximate logic synthesis,'' in \emph{Proc. IEEE Latin American
  Symp. Circuits Syst. (LASCAS)}, 2026, pp. 1--5.

\bibitem{meng2023mecals}
C.~Meng, J.~Sun, Y.~Mai, and W.~Qian, ``{MECALS}: A maximum error checking
  technique for approximate logic synthesis,'' in \emph{Proc. Design, Autom.
  Test Eur. Conf. Exhib. (DATE)}, 2023, pp. 1--6.

\bibitem{waicukauski1985ppsfp}
J.~A. Waicukauski, E.~B. Eichelberger, D.~O. Forlenza, E.~Lindbloom, and
  T.~McCarthy, ``Fault simulation for structured {VLSI},'' \emph{VLSI Syst.
  Des.}, vol.~6, no.~12, pp. 20--32, Dec. 1985.

\bibitem{gu2024ddpfsim}
F.~Gu, M.~Wang, J.~Mu, Z.~Liu, J.~Tang, H.~Wang, Y.~Wang, J.~Ye, H.~Li, and
  X.~Li, ``{DDP-Fsim}: Efficient and scalable fault simulation for
  deterministic patterns with two-dimensional parallelism,'' in \emph{Proc.
  IEEE/ACM Int. Conf. Comput.-Aided Design (ICCAD)}, 2024, pp. 1--9.

\bibitem{tang2025riros}
J.~Tang, J.~Mu, Z.~Liu, G.~Yu, T.~Hua, B.~Sun, S.~Liu, J.~Ye, and H.~Li,
  ``{RIROS}: A parallel {RTL} fault simulation framework with two-dimensional
  parallelism and unified schedule,'' in \emph{Proc. IEEE/ACM Int. Conf.
  Comput.-Aided Design (ICCAD)}, 2025, pp. 1--9.

\bibitem{ulrich1974concurrent}
E.~G. Ulrich and T.~Baker, ``Concurrent simulation of nearly identical digital
  networks,'' \emph{Computer}, vol.~7, no.~4, pp. 39--44, Apr. 1974.

\bibitem{huang2006simulation}
J.-L. Huang, J.~C.-M. Li, and D.~M. Walker, ``Logic and fault simulation,'' in
  \emph{{VLSI} Test Principles and Architectures: Design for Testability},
  L.-T. Wang, C.-W. Wu, and X.~Wen, Eds.\hskip 1em plus 0.5em minus 0.4em\relax
  Morgan Kaufmann, 2006, ch.~3, pp. 105--159.

\bibitem{amaru2015epfl}
L.~Amar\`{u}, P.-E. Gaillardon, and G.~{De Micheli}, ``The {EPFL} combinational
  benchmark suite,'' in \emph{Proc. Int. Workshop Logic Synthesis (IWLS)},
  2015, pp. 1--5.

\bibitem{rinfret2001bits}
D.~Rinfret, P.~O'Neil, and E.~O'Neil, ``Bit-sliced index arithmetic,'' in
  \emph{Proc. ACM SIGMOD Int. Conf. Manage. Data}, 2001, pp. 47--57.

\end{thebibliography}
\end{document}